\documentclass[11pt,a4paper]{article}

\usepackage[margin=2.5cm]{geometry}
\usepackage{amsmath}
\usepackage{newtxtext,newtxmath}

\usepackage{graphicx}
\usepackage{booktabs}
\usepackage{tabularx}
\usepackage{array}
\usepackage{makecell}
\usepackage[font=small,labelfont=bf]{caption}

\usepackage{cite}
\usepackage{jabbrv}

\usepackage{authblk}

\usepackage{siunitx}
\DeclareSIUnit{\cps}{cps}

\usepackage[
    colorlinks=true,
    linkcolor=black,
    citecolor=black,
    urlcolor=blue
]{hyperref}

\title{Non-cryogenic near-infrared single-photon detection with $70\%$ system efficiency}

\author[1]{Bo-Feng Gao\textsuperscript{\dag}}
\author[2,4]{An-Ran Guo\textsuperscript{\dag}}
\author[1,2]{Ming-Yang Zheng\textsuperscript{\dag}}
\author[3]{Dong An}
\author[1,2,3]{Zheng-Xiao Liu}
\author[1]{Kun-Peng Yi}
\author[2,3]{Chao Yu}
\author[1]{Guang-Kuo Si}
\author[4]{Jin-Long Jiao}
\author[1]{Ji-Chao Lin}
\author[1]{Bin Wang}
\author[1,2]{Xiu-Ping Xie}
\author[2,3]{Jun Zhang}
\author[1,2,3]{Qiang Zhang}
\author[2,3]{Jian-Wei Pan}

\affil[1]{Jinan Institute of Quantum Technology and CAS Center for Excellence in Quantum Information and Quantum Physics, University of Science and Technology of China, Jinan 250101, China}
\affil[2]{Hefei National Laboratory, University of Science and Technology of China, Hefei 230088, China}
\affil[3]{Hefei National Research Center for Physical Sciences at the Microscale and School of Physical Sciences,
 University of Science and Technology of China, Hefei 230026, China}
\affil[4]{The Department of Solid State Image Sensor, CETC No. 44 Research Institute, Chongqing 401332, China}

\date{}                   

\begin{document}
\maketitle

\begingroup
\renewcommand\thefootnote{\dag}
\footnotetext{These authors contributed equally to this work.}
\endgroup




\begin{abstract} 

 High-efficiency near-infrared single-photon detection without cryogenic cooling is important for the practical deployment of quantum communication, sensing, and metrology. Here, we demonstrate a free-running up-conversion single-photon detector achieving a system photon detection efficiency of $70.2\%$ at 1300 nm with a system dark count rate of 854 counts per second. This performance is enabled by a periodically poled thin-film lithium niobate waveguide with a photon-number conversion efficiency of $90.1\%$ and a silicon single-photon avalanche diode with a photon detection efficiency of $88\%$ at 780 nm. Waveguide sidewall polishing and tantalum pentoxide cladding reduce propagation losses, while an ultrathin surface doping layer and optimized optical absorption enhance the silicon detector efficiency. Efficient optical routing and filtering preserve the combined performance of these components. The silicon detector operates at 0 °C using thermoelectric cooling, and the complete system requires no cryogenic refrigeration. These results demonstrate a high-efficiency approach to near-infrared photon counting and support the development of practical single-photon detection systems for quantum technologies. Moreover, such a scheme could be extended across wavelengths ranging from the ultraviolet to the mid-infrared bands.
\end{abstract}

\section{Introduction}
Near-infrared (NIR) single-photon detectors (SPDs) have become an essential enabling technology for a broad range of quantum applications, including quantum communication \cite{sasaki_field_2011,korzh_provably_2015,boaron_secure_2018,chen_integrated_2021,pompili_realization_2021,neumann_continuous_2022,PhysRevLett.130.210801,knaut_entanglement_2024,stolk_metropolitan-scale_2024,liu_long-lived_2026}, optical quantum computing \cite{zhong_quantum_2020,arrazola_quantum_2021,madsen_quantum_2022,aghaee_rad_scaling_2025,liu_gaussian_2026}, and quantum sensing and metrology \cite{slussarenko_unconditional_2017,altmann_quantum-inspired_2018,thekkadath_quantum-enhanced_2020,rehain_noise-tolerant_2020,zhao_field_2021,wang_non-line--sight_2021}. In most  experiments requiring high system performance, superconducting nanowire single-photon detectors (SNSPDs) are the workhorse owing to their superior photon detection efficiency (PDE) and ultralow dark count rate (DCR) \cite{superconductor_2,superconductor_4,chang_detecting_2021,superconductor_3}. However, their reliance on bulky and costly cryogenic cooling systems remains a major obstacle to scalable field deployment. For a detection technology to serve as the backbone of future quantum technologies, miniaturization, low power consumption, robustness, and low cost must be considered alongside detection performance, making non-cryogenic SPDs particularly attractive.

InGaAs/InP avalanche photodiode SPDs provide an established approach to non-cryogenic NIR photon counting \cite{idquantique_id_qube_uln,ldpd_553,yuan_high_2007,lunghi_free-running_2012,fang_ingaasinp_2020,InGaAs_5},  with their practical utility demonstrated in deployed quantum communication networks \cite{pittaluga_long-distance_2025}. Their performance nevertheless involves trade-offs among detection efficiency, dark counts, and afterpulsing \cite{itzler_advances_2011,zhang2015advances,InGaAs_2}, with free-running devices reporting a PDE of $40\%$ \cite{InGaAs_3}. Up-conversion single-photon detectors (UCSPDs) offer an alternative by converting NIR photons to shorter wavelengths through sum-frequency generation \cite{origin_of_UCSPD} in periodically poled lithium niobate (PPLN) waveguides, followed by detection using silicon single-photon avalanche diodes (Si-SPADs) \cite{lasercomponents_apd,excelitas_spcm_nir}. This approach has been developed for quantum communication and weak-signal detection \cite{UCSPD_4,UCSPD_5,liu_experimental_2013,UCSPD_3,liao_long-distance_2017,smith2025remote}, with a previous demonstration achieving a system PDE of $40\%$ at \SI{1550}{\nano\meter} \cite{UCSPD_2}. The overall efficiency of a UCSPD is determined by the combined efficiencies of waveguide coupling, frequency conversion, optical routing and filtering, and silicon photon detection. Further improvements therefore require coordinated advances across the detection chain while maintaining effective suppression of pump-induced background noise.

Here, we demonstrate a free-running UCSPD achieving a system PDE of $70.2\%$ at \SI{1300}{\nano\meter} with a system DCR of 854 counts per second. This performance results from jointly improving the PPLN waveguide, Si-SPAD, and optical detection system. To improve the robustness of the detector, the periodically poled thin-film lithium niobate (TFLN) waveguide scheme was adopted. Chemical mechanical sidewall polishing and tantalum pentoxide cladding reduce the waveguide propagation loss to approximately \SI{0.1}{\decibel\per\centi\meter} at \SI{1300}{\nano\meter}, enabling an external waveguide photon-conversion efficiency of $90.1\%$. In parallel, an ultrathin entrance doping layer and improved optical absorption enable the Si-SPAD to achieve a PDE of $88\%$ at \SI{780}{\nano\meter}, with an intrinsic DCR of 154 counts per second at \SI{0}{\celsius}. Optimized optical routing and filtering preserve these component-level improvements in the complete detector. Both the waveguide and the Si-SPAD use thermoelectric temperature control, enabling high-efficiency NIR single-photon detection without cryogenic refrigeration.

\section{Frequency conversion: PPLN waveguide on TFLN}
\label{sec:ppln-waveguide}

\begin{figure}[htbp]
  \centering
  \includegraphics[width=1\linewidth]{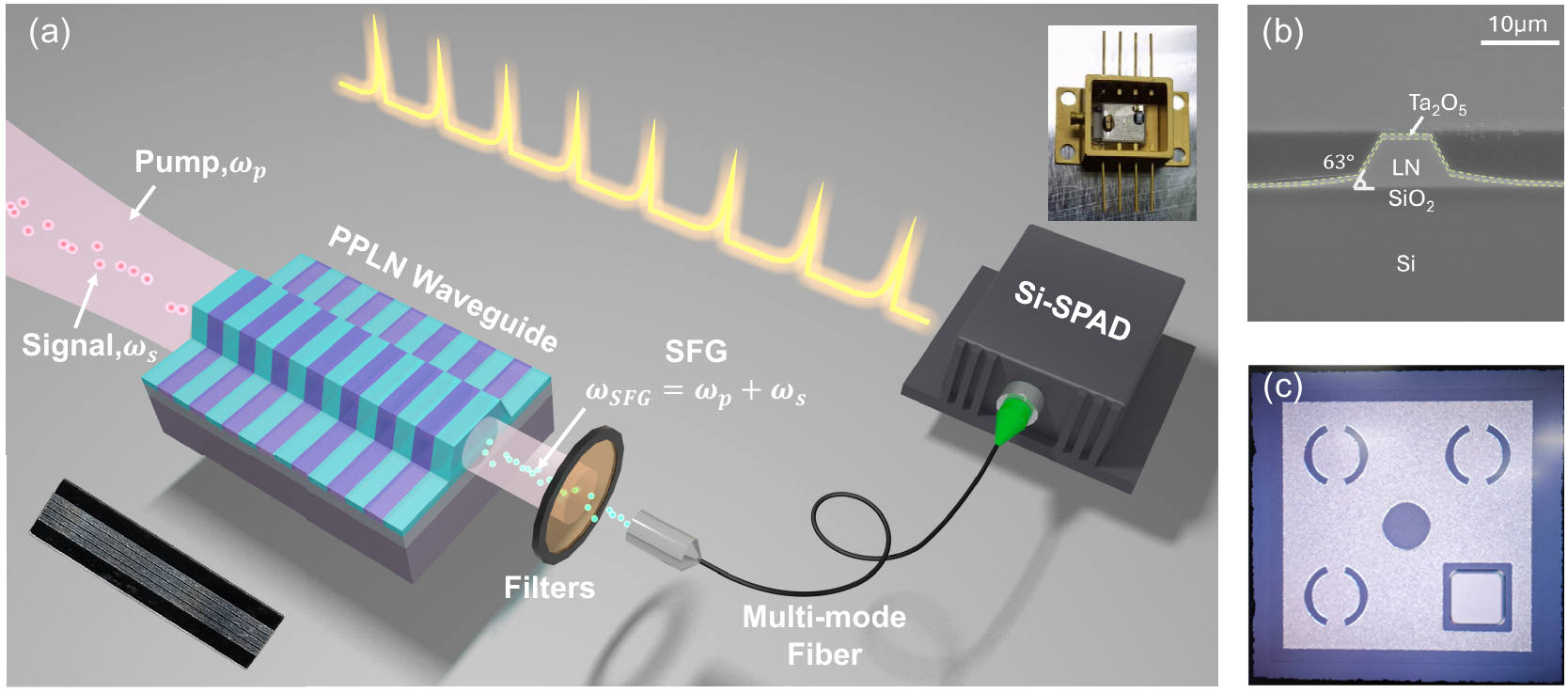}
  \captionsetup{width=1\linewidth} 
  \caption{(a) Conceptual overview of the UCSPD system. The signal ($\omega_s$) is combined with a strong pump ($\omega_p$) in a PPLN waveguide, where it is converted to the sum frequency ($\omega_{\mathrm{SFG}}=\omega_p+\omega_s$) through quasi-phase-matched sum-frequency generation; after spectral filtering, the up-converted photons are coupled through a multi-mode fiber to a Si-SPAD. Inset: photographs of the PPLN waveguide chip and the Si-SPAD device. (b) Cross-sectional scanning electron microscopy (SEM) image of the PPLN waveguide, showing the LN core on the SiO$_2$ buffer layer, the Ta$_2$O$_5$ top cladding, and the etched sidewall with an angle of $63^\circ$. (c) Optical micrograph of the backside-illuminated Si-SPAD chip.}
  \label{fig:system-overview}
\end{figure}

A conceptual overview of our PPLN-waveguide-based UCSPD is shown in Fig.~\ref{fig:system-overview}. The detector consists primarily of a PPLN waveguide for frequency conversion and a Si-SPAD for photon detection, while the free-space optical system routes the photons and provides the required filtering of noise photons. In the UCSPD system, the incident NIR signal photons and the strong pump field are coupled into the waveguide with both polarizations aligned with the extraordinary axis of the PPLN. They then interact within the waveguide to generate extraordinarily polarized light at a shorter wavelength through sum-frequency generation (SFG). This process exploits the largest second-order nonlinear tensor component of lithium niobate ($d_{33}$), with the quasi-phase-matching (QPM) condition satisfied through periodic electric-field poling with a period of $\Lambda$ \cite{boyd2008nonlinear}. In this process, the NIR signal photons are up-converted into the visible band while preserving their quantum states \cite{kumar1990quantum}. The up-converted signal passes through the filtering module and is coupled into a Si-SPAD for highly efficient detection.

In this work, we target the 1300 nm band to achieve an ultrahigh system PDE. Since the PDE of a UCSPD is governed by the combined efficiencies of the waveguide, the optical system, and the Si-SPAD, our optimization focuses on improving the waveguide conversion efficiency and Si-SPAD PDE while employing high-efficiency commercial components in the remaining optical system. 

\subsection{Waveguide design}

The present UCSPD employs a thin-film PPLN ridge waveguide, in place of the reverse-proton-exchanged (RPE) PPLN waveguide which suffers from phase-matching wavelength drift and low damage threshold ~\cite{asobe2001reducing,chen2006wavelength,pal2015photorefractive,suntsov2021watt}. This platform transition was motivated by the goal of device robustness and a higher-performance future based on ultralow propagation loss \cite{shams-ansari_reduced_2022}. The PPLN ridge waveguide is designed and fabricated for sum-frequency generation (SFG), converting \SI{1300}{\nano\meter} photons to \SI{780}{\nano\meter} photons using a \SI{1950}{\nano\meter} pump. The waveguides are fabricated on a $z$-cut lithium niobate on insulator (LNOI) wafer (NANOLN Inc.) consisting of a \SI{7.5}{\micro\meter}-thick MgO-doped single-crystal LN film, a \SI{2}{\micro\meter}-thick buried $\mathrm{SiO_2}$ layer, and a silicon substrate. The waveguide conversion efficiency can be maximized by reducing the propagation losses ($\alpha$) of the signal and SFG photons, increasing the signal photon coupling efficiency ($\eta_{\mathrm{coupling}}$) at the input facet, and operating at the optimal pump power to maximize the internal conversion efficiency. The waveguide structure and fabrication process are carefully optimized to achieve the desired performance.


The waveguide geometry is parameterized by its top width ($W$) and ridge height ($H$), while its sidewall angle ($\theta$) is approximately \SI{63}{\degree}, as determined by the current LN etching recipe. In the current design, tantalum pentoxide (tantala) is selected as the upper cladding material. Tantala exhibits a wide transparency window, and its low deposition temperature and low film stress \cite{zhang_tantalum_2024,brodnik_monolithic_2026} make it suitable for deposition by electron-beam evaporation after waveguide fabrication. The refractive index of tantala (2.0979 at \SI{780}{\nano\meter} and 2.0657 at \SI{1300}{\nano\meter} \cite{bright_infrared_2013}) is close to the extraordinary refractive index of MgO-doped LN (2.1699 at \SI{780}{\nano\meter} and 2.1383 at \SI{1300}{\nano\meter} \cite{gayer_temperature_2008}). Therefore, tantala reduces the refractive index contrast at the sidewalls compared with air cladding, thereby reducing sidewall scattering losses \cite{hammer_estimation_2024, mckay_high-confinement_2023}. Simulations are performed over $W$ and $H$ to maximize $\eta_{\mathrm{coupling}}$ and minimize $\alpha$ with the selected tantala upper cladding and silicon dioxide lower cladding.

The propagation loss $\alpha$ in the waveguide is primarily attributed to scattering caused by sidewall fabrication defects \cite{payne_theoretical_1994,barwicz_three-dimensional_2005,hammer_estimation_2024}. Here, we quantify the scattering strength using a simulated, power-normalized measure $Q$ of the electric field intensity near the sidewalls:
\begin{equation}
\begin{gathered}
\alpha = \epsilon'' Q,
\\
\text{with} \quad
Q =
\frac{\omega\varepsilon_{0}}{4P}
\iint_{\Omega}
\lvert E\rvert^{2}\,\mathrm{d}y\,\mathrm{d}z,
\quad \text{and} \quad
P =
\frac{1}{2}\operatorname{Re}
\left[
\iint
\left(
E_{y}^{*}H_{z}
-
E_{z}^{*}H_{y}
\right)
\,\mathrm{d}y\,\mathrm{d}z
\right],
\label{eq:sidewall-scattering-loss}
\end{gathered}
\end{equation}
where the squared electric field magnitude is integrated over a thin fictitious layer surrounding the sidewalls, denoted by $\Omega$. The calculated $Q$ is proportional to the propagation loss $\alpha$, with $\epsilon''$ determined by the degree of sidewall roughness \cite{hammer_estimation_2024}. At both \SI{780}{\nano\meter} and \SI{1300}{\nano\meter}, the electric field magnitude at the sidewalls decreases with increasing $W$, while the etched sidewall area decreases with decreasing $H$, leading to smaller $Q$ values for these geometries (see Supplementary Fig.~S4(a) for the distribution of $Q$ across different geometries).

The signal photon coupling efficiency $\eta_{\mathrm{coupling}}$ is quantified by maximizing the normalized overlap between the fundamental transverse-magnetic ($\mathrm{TM}_{00}$) waveguide mode ($E_{\mathrm{TM_{00}}}$) and a Gaussian field with an adjustable mode diameter ($E_{\mathrm{G(r)}}$):
\begin{equation}
\eta_{\mathrm{coupling}}
=
\frac{
\left|
\displaystyle\iint
E_{\mathrm{G(r)}}^{*}(y,z)\,
E_{\mathrm{TM_{00}}}(y,z)
\,\mathrm{d}y\,\mathrm{d}z
\right|^{2}
}{
\left(
\displaystyle\iint
\left|E_{\mathrm{G(r)}}(y,z)\right|^{2}
\,\mathrm{d}y\,\mathrm{d}z
\right)
\left(
\displaystyle\iint
\left|E_{\mathrm{TM_{00}}}(y,z)\right|^{2}
\,\mathrm{d}y\,\mathrm{d}z
\right)
}.
\label{eq:gaussian-mode-overlap}
\end{equation}
This models an optical fiber mode focused onto the waveguide input facet by an imaging system with an adjustable lens configuration. The simulated $\eta_{\mathrm{coupling}}$ estimates the maximum fraction of the incident free-space optical power that can be coupled into the $\mathrm{TM}_{00}$ guided mode. As shown in Supplementary Fig.~S4(b), a smaller $W$ and a larger $H$ generally produce a more circular mode profile and thus a higher $\eta_{\mathrm{coupling}}$. 

To balance high $\eta_{\mathrm{coupling}}$ and low $\alpha$, we set the waveguide top width ($W$) to \SI{5.6}{\micro\meter} and the ridge height ($H$) to \SI{6.8}{\micro\meter}. This cross section yields a theoretical coupling efficiency $\eta_{\mathrm{coupling}}$ of $96.3\%$ (\SI{0.164}{\decibel} coupling loss), without significantly increasing the propagation losses of either the signal or SFG photons. See Supplementary Note~2 for a detailed discussion.

\begin{figure}[htbp]
  \centering
  \includegraphics[width=1\linewidth]{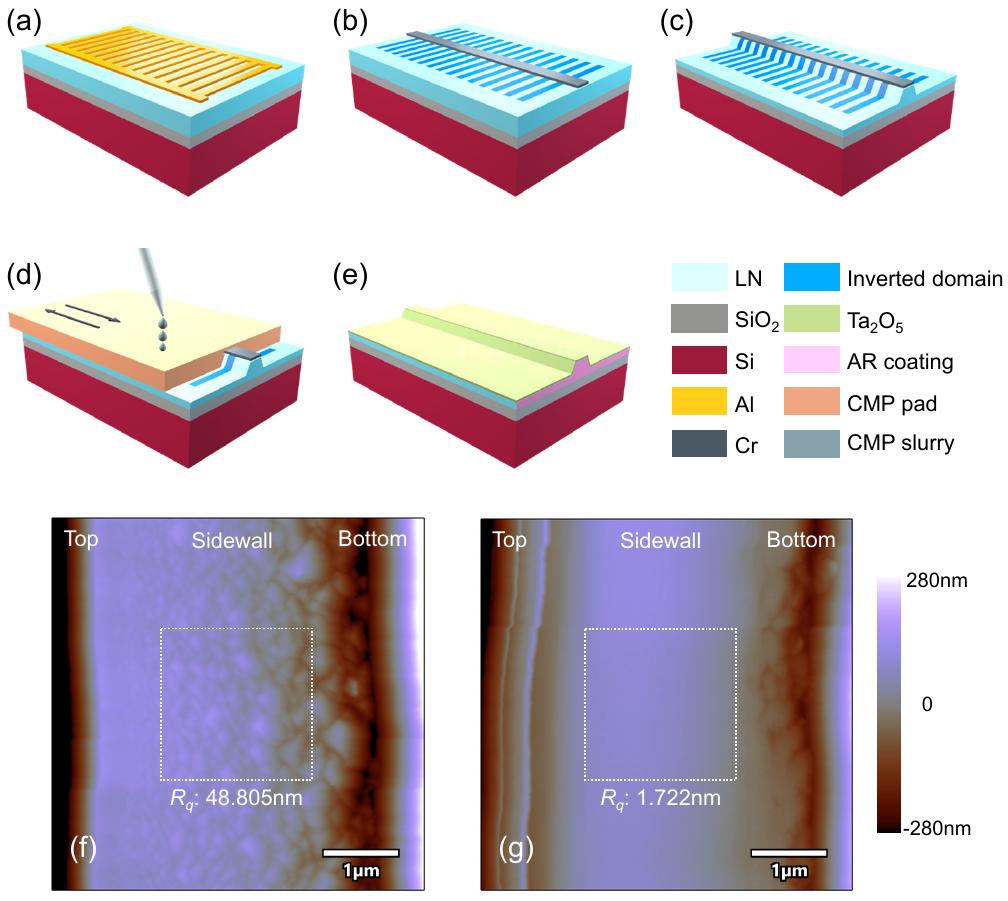}
  \captionsetup{width=1\linewidth} 
  \caption{Schematic of the device fabrication process. (a) Aluminum electrode deposition and patterning, followed by periodic poling of lithium niobate; (b) removal of the aluminum electrodes and deposition and patterning of the chromium hard mask; (c) waveguide definition by inductively coupled plasma (ICP) etching; (d) sidewall polishing by chemical mechanical polishing (CMP); (e) removal of chromium, deposition of tantalum pentoxide, facet polishing, and anti-reflection coating; (f), (g) atomic force microscopy (AFM) images of the waveguide sidewall before and after polishing, respectively.}
  \label{fig:waveguide-fabrication}
\end{figure}

\subsection{Fabrication process}
The waveguide fabrication process is illustrated in Fig.~\ref{fig:waveguide-fabrication}. Periodic aluminum electrodes are formed on the wafer, and sequences of high-voltage pulses are applied to the electrodes to perform periodic poling. Then, a chromium (Cr) hard mask is sputtered onto the poled TFLN wafer, and waveguide widths are defined in the Cr layer by ultraviolet photolithography and dry etching. The patterned Cr layer subsequently serves as the etching mask for lithium niobate during ICP etching with $\mathrm{Ar}^+$ ions. The Cr mask provides sufficient etch selectivity to form ridge structures several micrometers deep. An SEM image of the waveguide cross section is shown in Fig.~\ref{fig:system-overview}(b), revealing slight deviations from the ideal trapezium shape due to fabrication variations.

After waveguide etching, pronounced depressions are observed on the sidewalls using AFM, as shown in Fig.~\ref{fig:waveguide-fabrication}(f). These defects increase the photon propagation loss by increasing $\epsilon''$ in Eq.~\eqref{eq:sidewall-scattering-loss}. This effect is especially significant for the shorter-wavelength SFG photons, which are more strongly affected by Rayleigh scattering induced by submicrometer-scale defects. To mitigate this effect, we perform chemical mechanical polishing (CMP) of the sidewalls after waveguide etching, as shown in Fig.~\ref{fig:waveguide-fabrication}(d). The waveguide chip is secured in a clamp and brought into contact with a velvet polishing pad, with back-and-forth motion parallel to the waveguide. During CMP, slurry is continuously dispensed onto the moving polishing pad to provide the abrasive medium required for material removal. The top surface of the waveguide is protected by the Cr mask while the sidewalls are polished. As shown in Fig.~\ref{fig:waveguide-fabrication}(g), this process produces a much smoother sidewall topography with almost no observable defects.

After CMP, we coat the polished sidewalls with tantala to fill residual nanometer-scale depressions, providing a smoother refractive index profile at the sidewall. We measure the propagation losses of the waveguides after sidewall treatment, obtaining around \SI{0.1}{\decibel\per\centi\meter} propagation loss at \SI{1300}{\nano\meter}, much lower than that of the untreated waveguides (loss $\sim$\SI{0.9}{\decibel\per\centi\meter}). See Supplementary Note~3 for a detailed characterization of the propagation loss. To further minimize the overall waveguide insertion loss, the input facet of the waveguide is polished at \ang{0} and anti-reflection (AR) coated for \SI{1300}{\nano\meter} and \SI{1950}{\nano\meter}. The output facet is polished at \ang{5.2} to reduce parasitic Fabry--P\'erot interference and AR-coated for \SI{1300}{\nano\meter} and \SI{780}{\nano\meter}.

\subsection{Frequency conversion performance characterization}

\begin{figure}[htbp]
  \centering
  \includegraphics[width=1\linewidth]{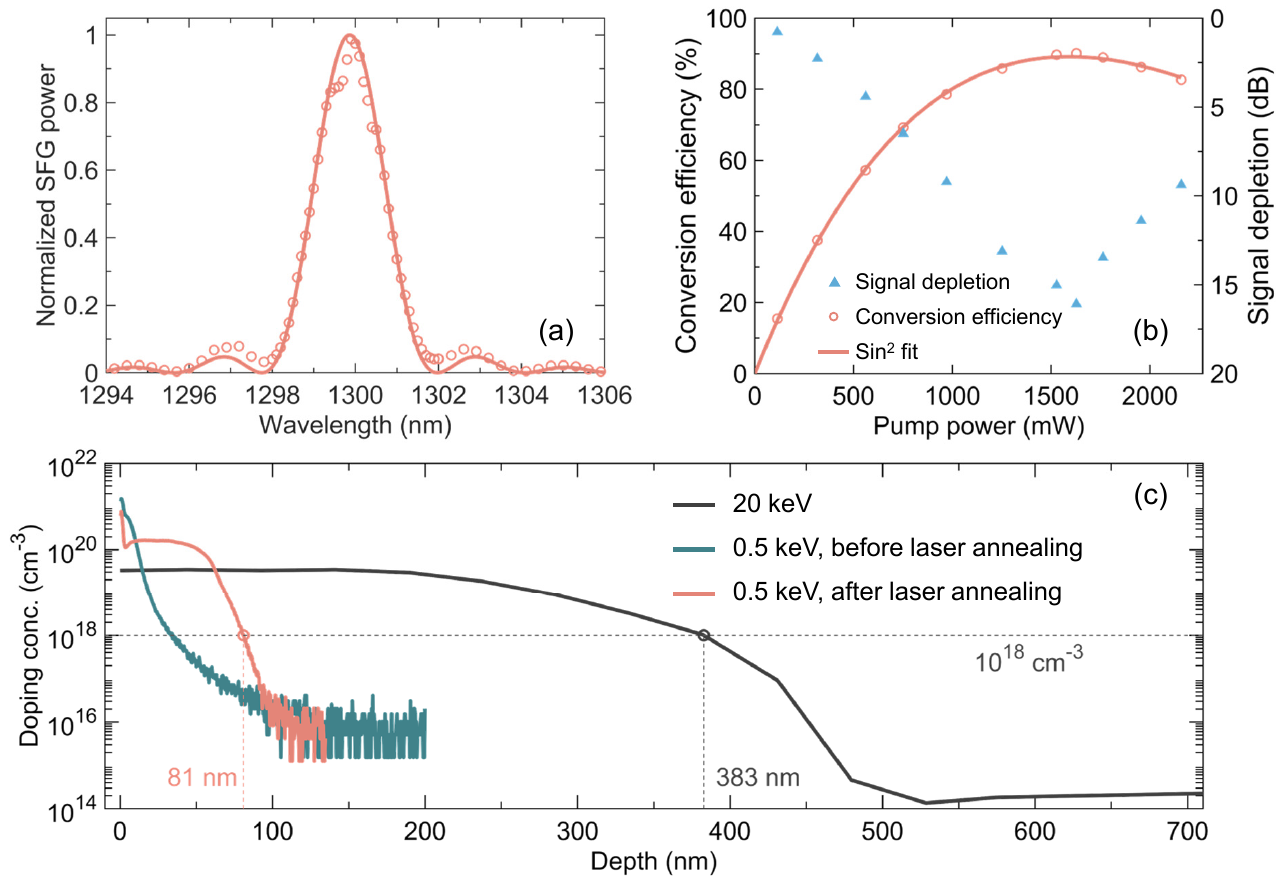}
  \captionsetup{width=1\linewidth} 
  \caption{(a) QPM tuning curve; (b) waveguide conversion efficiency (left axis) and signal depletion (right axis) as functions of pump power. The red solid lines show fits based on the theoretical conversion model; (c) Boron dopant concentration as a function of depth. The black curve shows the dopant profile obtained by conventional high-energy (\SI{20}{\kilo\electronvolt}) ion implantation, measured by spreading resistance profiling (SRP). The blue curve shows the profile after low-energy (\SI{0.5}{\kilo\electronvolt}) ion implantation and before laser annealing, while the red curve shows the corresponding profile after laser annealing; both profiles were measured by secondary ion mass spectrometry (SIMS). The effective doping depths of approximately \SI{383}{\nano\meter} and \SI{81}{\nano\meter} are defined at a dopant concentration of \SI{1e18}{\per\centi\meter\cubed}.}
  \label{fig:waveguide-conversion-characterization}
\end{figure}

The cross section of the fabricated waveguide is shown in Fig.~\ref{fig:system-overview}(b). The lithographic and hard-mask pattern-transfer biases result in a fabricated top width of $W=\SI{6.2}{\micro\meter}$. In addition, the etched waveguide deviates from the ideal trapezoidal cross section: extended footings with much shallower sidewall angles form at the bottom corners because of sidewall micromasking caused by LN redeposition. This reduces the effective ridge height to $H=\SI{6}{\micro\meter}$. As shown in Supplementary Fig.~S4(c), these geometric deviations slightly reduce the predicted $\eta_{\mathrm{WG}}$ from $93.7\%$ to $93.5\%$. The frequency conversion performance of the PPLN waveguide is experimentally characterized using a tunable continuous-wave (CW) \SI{1300}{\nano\meter} fiber laser (Santec) as the signal source and a home-built CW \SI{1950}{\nano\meter} fiber laser with a polarization-maintaining output as the pump source. The \SI{1950}{\nano\meter} seed laser output is amplified by a thulium-doped fiber amplifier (TDFA), providing sufficient optical power for the SFG process. The waveguide tuning curve is obtained by fixing the pump wavelength at \SI{1950}{\nano\meter} and sweeping the signal wavelength around \SI{1300}{\nano\meter}. The SFG power is measured with the polarizations of both the signal and pump aligned to excite the $\mathrm{TM}_{00}$ waveguide mode. The fabricated waveguide has a poling period of
$\Lambda=\SI{18.6}{\micro\meter}$. As shown in Fig.~\ref{fig:waveguide-conversion-characterization}(a), at a waveguide temperature of \SI{64.5}{\celsius}, the QPM center wavelength for the signal is \SI{1300}{\nano\meter}, with a measured full width at half maximum (FWHM) of \SI{1.87}{\nano\meter}, in close agreement with the simulated value of \SI{1.97}{\nano\meter}. The line shape of the QPM tuning curve also agrees well with the theoretical $\operatorname{sinc}^2$ profile, indicating good longitudinal uniformity of the periodic poling and waveguide geometry.

The waveguide conversion efficiency is defined as
\begin{equation}
\eta_{\mathrm{WG}} = \frac{P_{\mathrm{SFG}}\lambda_{\mathrm{SFG}}}{P_{\mathrm{signal}}\lambda_{\mathrm{signal}}},
\label{eq:waveguide-conversion-efficiency}
\end{equation}
where $P_{\mathrm{signal}}$ is the signal power measured at the waveguide input facet, and $P_{\mathrm{SFG}}$ is the generated \SI{780}{\nano\meter} power measured at the waveguide output facet. This efficiency accounts for facet coupling, propagation losses of the
signal and SFG photons, and the internal frequency-conversion process. Fig.~\ref{fig:waveguide-conversion-characterization}(b) shows the measured $\eta_{\mathrm{WG}}$ as a function of pump power measured at the waveguide output, together with a fit to the analytical model
\begin{equation}
    \eta_{\mathrm{WG}} = \eta_{\mathrm{max}}\sin^2\left(\sqrt{\eta_{\mathrm{norm}}P_{\mathrm{pump}}}\,L\right),
\label{eq:conversion-efficiency-model}
\end{equation}
where $\eta_{\mathrm{max}}$ is the maximum waveguide conversion efficiency, $\eta_{\mathrm{norm}}$ is the normalized conversion efficiency, $P_{\mathrm{pump}}$ is the pump power measured at the waveguide output, and $L$ is the waveguide length \cite{derivation_conversion_efficiency}. The fabricated waveguide has a length of $L=1~\mathrm{cm}$. As shown in Fig.~\ref{fig:waveguide-conversion-characterization}(b), a maximum waveguide conversion efficiency of $90.1\%$ is obtained at a pump power of \SI{1.63}{\watt}, corresponding to a fitted normalized conversion efficiency of \SI{151}{\percent\per\watt\per\centi\meter\squared}, which is $75.1\%$ of the simulated value of \SI{201}{\percent\per\watt\per\centi\meter\squared}. See Supplementary Note~4 for a detailed description of the simulation of $\eta_{\mathrm{norm}}$. Signal depletion is also characterized and is defined as $10\log_{10}(P_{\mathrm{off}}/P_{\mathrm{on}})$, where $P_{\mathrm{off}}$ and $P_{\mathrm{on}}$ are the signal powers measured at the waveguide output with the pump off and on, respectively. A maximum signal depletion of \SI{16.1}{\decibel}, corresponding to an inferred internal conversion efficiency of $97.5\%$, is achieved at a pump power of \SI{1.63}{\watt}. The high waveguide conversion efficiency contributes to the high overall PDE of the UCSPD system. 

The relatively large total thickness variation (TTV) of the wafer used in this work limits the waveguide length over which uniform quasi-phase matching and high conversion efficiency can be maintained.
This length limitation contributes to the relatively high pump power of 1.63~W required by the present 1-cm-long waveguide
to reach its maximum conversion efficiency. Reducing the TTV through thickness-trimming techniques\cite{chen2025high,kopparapu2026deterministic,wang2025high} offers a promising route to extending the waveguide length while preserving uniform quasi-phase matching, which would in turn lower the pump-power requirement for efficient frequency conversion.

\section{SFG photon detection: Si-SPAD}
\label{sec:si-spad-design-fabrication}

The PDE of state-of-the-art commercial Si-SPADs at \SI{780}{\nano\meter} generally remains below $75\%$ \cite{lasercomponents_apd,excelitas_spcm_nir}. Further improvement requires increasing both the quantum efficiency and the avalanche probability.

The quantum efficiency ($\eta_{\mathrm{quantum}}$) can be expressed as 
\begin{equation}
    \eta_{\mathrm{quantum}} = (1-R)\mathrm{e}^{-\alpha_{\mathrm{Si}} D}\left(1-\mathrm{e}^{-\alpha_{\mathrm{Si}} W_{\mathrm{dep}}}\right),
\end{equation}
where $R$ is the device surface reflectance, $\alpha_{\mathrm{Si}}$ is the absorption coefficient of silicon, $D$ is the surface dead layer thickness, and $W_{\mathrm{dep}}$ is the depletion layer thickness. In the backside-illuminated structure, a heavily doped $p^+$ layer is formed at the illuminated surface of the diode to provide an ohmic contact. This forms a dead layer in which the high dopant concentration leads to strong recombination of photogenerated carriers, so photons absorbed in this layer do not contribute to avalanche events. Therefore, the dead layer thickness strongly affects the device PDE, and a small $D$ is desirable to minimize photon absorption in this layer. We introduce a novel process for forming the heavily doped $p^+$ layer using low-energy dopant implantation followed by laser annealing for dopant activation. In our process, boron ions are first implanted into the device surface at an energy of \SI{0.5}{\kilo\electronvolt}, followed by laser annealing to activate and redistribute the implanted dopants. As shown in Fig.~\ref{fig:waveguide-conversion-characterization}(c), the dopant concentration profiles measured by secondary ion mass spectrometry (SIMS) confirm the formation of an ultrathin $p^+$ layer with $D\approx\SI{81}{\nano\meter}$ and a dopant concentration above \SI{1e20}{\per\centi\meter\cubed}. This layer is approximately $4.7$ times thinner than the $p^+$ layer with $D\approx\SI{383}{\nano\meter}$ formed by conventional implantation at \SI{20}{\kilo\electronvolt}. This reduction in thickness substantially reduces photon absorption in the $p^+$ dead layer while maintaining excellent ohmic contact with the external circuit. 

Further refinements to improve $\eta_{\mathrm{quantum}}$ include minimizing the surface reflectance $R$ and increasing the effective optical path length within the depletion layer. An optimized double-layer AR coating consisting of $\mathrm{Si}_3\mathrm{N}_4$ and $\mathrm{SiO}_2$ is deposited on the illuminated surface. The $\mathrm{Si}_3\mathrm{N}_4$ and $\mathrm{SiO}_2$ layers are fabricated with thicknesses of \SI{70}{\nano\meter} and \SI{35}{\nano\meter}, respectively, yielding a measured reflectance of approximately $1\%$ at \SI{780}{\nano\meter} under normal incidence. See Supplementary Fig.~S6 for the measured surface reflectance as a function of wavelength. In addition, an aluminum reflector is introduced beneath the $n^+$ layer of the diode to reflect unabsorbed photons back into the depletion layer for a second pass. This increases the effective optical path length within the depletion layer for the reflected photons, thereby improving photon absorption efficiency without increasing the physical depletion layer thickness $W_{\mathrm{dep}}$ or compromising avalanche performance. 

The avalanche probability ($\eta_{\mathrm{avalanche}}$) is determined by the diode junction structure, doping profile, and excess bias voltage. In this work, the Si-SPAD adopts a reach-through structure similar to that reported in our previous work \cite{an2025silicon}. We use a complementary doping process with boron and phosphorus to define the avalanche region with an optimized electric field profile and reduced lattice damage \cite{guo2024fabrication}. 

Incident photons are directly coupled to the Si-SPAD chip through a multi-mode fiber with a core diameter of \SI{62.5}{\micro\meter}. The photosensitive area
has a diameter of \SI{100}{\micro\metre}, which facilitates efficient
collection of the fiber output. Combining these improvements in $\eta_{\mathrm{quantum}}$ and $\eta_{\mathrm{avalanche}}$, our Si-SPAD module achieves a PDE of $88\%$ at \SI{780}{\nano\meter}, as characterized using a pulsed laser. It exhibits a DCR of $154~\mathrm{cps}$ and an afterpulse probability of $\sim3.3\%$ when thermoelectrically cooled to \SI{0}{\celsius}. The spectral band of high PDE matches the wavelength of the \SI{780}{\nano\meter} photons generated by SFG in our system, contributing to the high overall PDE of the UCSPD.

\section{Ultrahigh-efficiency UCSPD system}
\label{sec:ucspd-system-characterization}

\begin{figure}[htbp]
  \centering
  \includegraphics[width=1\linewidth]{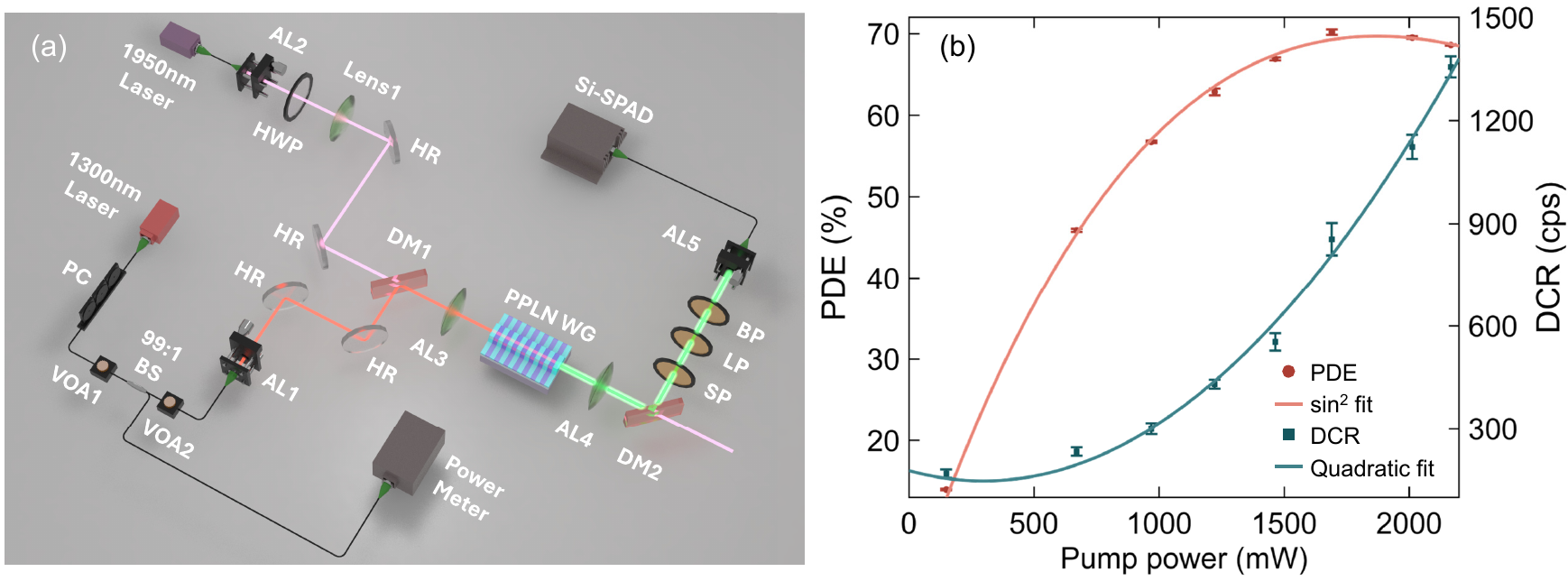}
  \captionsetup{width=1\linewidth} 
  \caption{(a) Schematic of the UCSPD system. AL: aspheric lens; HWP: half-wave plate; HR: high-reflectivity mirror; DM: dichroic mirror; PC: polarization controller; VOA: variable optical attenuator; BS: beam splitter; PPLN WG: periodically poled lithium niobate waveguide; BP: band-pass filter; LP: long-pass filter; SP: short-pass filter; Si-SPAD: silicon single-photon avalanche diode; (b) Photon detection efficiency (PDE; red circles, left axis) and dark count rate (DCR; blue squares, right axis) of the UCSPD as functions of pump power measured at the waveguide output. The curves show a $\sin^2$ fit to the PDE data and a quadratic fit to the DCR data, respectively. Error bars indicate the repeatability of the PDE and DCR measurements, expressed as $\pm 1$ standard deviation.}
  \label{fig:ucspd-optical-setup}
\end{figure}

A schematic of the UCSPD system is shown in Fig.~\ref{fig:ucspd-optical-setup}. Photons are coupled into and out of the waveguide using free-space optics. A \SI{1950}{\nano\meter} polarization-maintaining CW fiber laser serves as the pump source for up-converting the \SI{1300}{\nano\meter} signal photons to \SI{780}{\nano\meter}. The pump beam is collimated using an aspheric lens (AL2, $f = \SI{18}{\milli\meter}$), with its polarization adjusted by a half-wave plate (HWP) to predominantly excite the $\mathrm{TM}_{00}$ waveguide mode, and is then steered by high-reflectivity (HR) mirrors toward the dichroic mirror DM1. In the signal path, an attenuated \SI{1300}{\nano\meter} CW laser serves as a weak coherent source. After polarization alignment and attenuation to a low photon flux, the signal beam is collimated into free space using an aspheric lens (AL1, $f = \SI{9.6}{\milli\meter}$), steered by HR mirrors, and combined with the pump beam at DM1. The copropagating pump and signal beams are then coupled into the PPLN waveguide through another aspheric lens (AL3, $f = \SI{6.24}{\milli\meter}$). An additional plano-convex lens (Lens1, $f = \SI{125}{\milli\meter}$) is introduced in the pump arm to provide flexible control over the Gaussian beam waist size and position, enabling simultaneous optimization of the coupling efficiencies for the signal and pump beams. The focal lengths of these lenses are carefully selected so that the Gaussian modes emerging from the optical fibers are imaged onto the waveguide input facet with maximum overlap with the $\mathrm{TM}_{00}$ waveguide mode. This design achieves high coupling efficiency while suppressing the excitation of higher-order modes for both the signal and pump beams.


\begin{table}[htbp]

  \caption{Performance comparison between this work and representative
  near-infrared single-photon detectors.}
  \label{tab:detector_comparison}
    \centering
    \renewcommand{\tabularxcolumn}[1]{m{#1}}
    \begin{tabularx}{\linewidth}{
        @{}
        >{\raggedright\arraybackslash}m{0.23\linewidth} 
        >{\centering\arraybackslash}X   
        >{\centering\arraybackslash}X
        >{\centering\arraybackslash}X
        @{}
    }

    \hline
    Detector
    & This work: PPLN ridge waveguide UCSPD
    & PPLN RPE waveguide UCSPD\cite{UCSPD_2}
    & InGaAs/InP SPD\cite{InGaAs_3} \\
\hline

    Wavelength
    & \qty{1300}{\nano\meter}
    & \qty{1550}{\nano\meter}
    & \qty{1550}{\nano\meter} \\
\hline
    Operating mode
    & Free-running
    & Free-running
    & Free-running \\
\hline
    PDE
    & 70.2\%
    & 40.0\%
    & 40.0\% \\
\hline
    DCR
    & \makecell[c]{854~cps\\($\mathrm{FB}=1$~nm)\textsuperscript{1}}
    & \makecell[c]{200~cps \\ ($\mathrm{FB}=0.1$~nm)}
    & \qty{2300}{\cps} \\
\hline
    Afterpulse probability
    & $\sim$ 3.3\% 
    & < 3.0\% 
    & 8.0\% at 40\% PDE \\
\hline
    Dead time
    & $\sim$\qty{175}{\nano\second} 
    & \qty{28}{\nano\second} 
    & \qty{10}{\micro\second} \\
\hline
    Cooling method/operating temperature
    &\makecell[c]{\SI{0}{\celsius}\\ (Thermoelectric\\cooler)}
    &\makecell[c]{$\sim$\SI{-30}{\celsius}\\ (Thermoelectric\\cooler)}
    &\makecell[c]{\SI{-60}{\celsius}\\ (Thermoacoustic\\cryocooler)} \\
\hline
\end{tabularx}
\par
\raggedright 
\footnotesize
\textsuperscript{1}FB denotes the bandwidth of the filtering system.



  
\end{table}








To satisfy the QPM condition, the waveguide temperature is stabilized at \SI{64.5}{\celsius} using a thermoelectric cooler (TEC). At the waveguide output, the SFG photons are collected by an aspheric lens with a high numerical aperture (AL4, $\mathrm{NA} = 0.64$) to maximize the collection efficiency. The residual pump field is then separated from the up-converted \SI{780}{\nano\meter} photons by a long-pass dichroic mirror (DM2). In UCSPDs, background noise arises primarily from pump-induced nonlinear processes, including Raman scattering, second-harmonic generation (SHG), third-harmonic generation (THG), and other cascaded nonlinear processes. To reject these noise photons, the up-converted \SI{780}{\nano\meter} photons are directed through a cascaded filter set comprising a short-pass filter with a cutoff wavelength of \SI{860}{\nano\meter}, a long-pass filter with a cutoff wavelength of \SI{767}{\nano\meter}, and a band-pass filter centered at \SI{780}{\nano\meter} with a bandwidth of \SI{1}{\nano\meter}. The filtered \SI{780}{\nano\meter} photons are finally coupled into an AR-coated multi-mode fiber through an aspheric lens collimator (AL5) and detected by the Si-SPAD. The measured efficiencies of the individual system components are listed in Supplementary Table~S1. See Supplementary Table~S2 for the measured transmission efficiency of each relevant optical component. With the improved waveguide conversion efficiency and optical system design, the overall optical conversion efficiency, excluding the Si-SPAD PDE, increases from the previously reported best value of $73.2\%$ to $80.4\%$ \cite{UCSPD_2}.

To characterize the single-photon detection performance of the UCSPD system, the input signal power is attenuated to approximately \SI{-108.159}{dBm} using VOA1, the $99:1$ beam splitter, and VOA2, corresponding to a photon flux of $1.0\times10^5~\mathrm{photons\,s^{-1}}$ at \SI{1300}{\nano\meter}. The measured PDE and DCR of the UCSPD are shown in Fig.~\ref{fig:ucspd-optical-setup}(b). The PDE is calculated as
\begin{equation}
\mathrm{PDE}=\frac{C_{\mathrm{detected}}(1-P_{\mathrm{ap}})-\mathrm{DCR}}{C_{\mathrm{input}}},
\label{eq:ucspd-photon-detection-efficiency}
\end{equation}
where $C_{\mathrm{detected}}$ is the total count rate registered by the Si-SPAD with both the signal and pump on, $P_{\mathrm{ap}}$ is the Si-SPAD afterpulse probability, $\mathrm{DCR}$ is the system dark count rate measured with the signal blocked and the pump on, and $C_{\mathrm{input}}$ is the incident photon flux of the \SI{1300}{\nano\meter} signal. As shown in Fig.~\ref{fig:ucspd-optical-setup}(b), a maximum PDE of $70.2\%$ is achieved with a corresponding DCR of $854~\mathrm{cps}$. To the best of our knowledge, this represents the highest PDE reported for UCSPDs.


In Table~\ref{tab:detector_comparison}, we compare these results with representative free-running near-infrared single-photon detectors. The PPLN RPE-waveguide UCSPD\cite{UCSPD_2} and the InGaAs/InP SPD\cite{InGaAs_3} both exhibit a PDE of 40.0\%, whereas our detector achieves a system PDE of 70.2\%, approximately 1.76 times that of these two detectors. Based on the filtering system with 1 nm bandwidth, the corresponding DCR is \SI{854}{\cps}, which is higher than the \SI{200}{\cps} reported for the previous UCSPD with an etalon-based filtering of 0.1 nm bandwidth but substantially lower than the \SI{2300}{\cps} of the InGaAs/InP detector. Furthermore, both the PPLN waveguide and the Si-SPAD require only thermoelectric temperature control, whereas the InGaAs/InP detector used for comparison operates at \SI{213}{\kelvin} and requires a thermoacoustic cryocooler. Overall, our UCSPD combines high PDE, sub-kcps DCR, and non-cryogenic operation.

\section{Conclusion and Discussion}
\label{sec:conclusion}

In this work, we demonstrate a systematic approach to achieving an ultrahigh PDE in non-cryogenic single-photon detection by developing an up-conversion single-photon detector based on a PPLN ridge waveguide. The combination of a PPLN waveguide with a waveguide conversion efficiency of $90.1\%$ and a Si-SPAD with an independently measured PDE of $88\%$ yields a system PDE of $70.2\%$ with a DCR of $854~\mathrm{cps}$. This detector achieves state-of-the-art performance among non-cryogenic, free-running NIR single-photon detectors, with the operating temperatures of both the waveguide and the Si-SPAD controlled using thermoelectric coolers. The overall performance highlights the strong potential of UCSPD technology for NIR single-photon detection and supports its prospects for large-scale field deployment in future quantum communication, quantum sensing, and quantum metrology.  


The UCSPD demonstrated in this work can be extended across wavelengths ranging from the ultraviolet to the mid-infrared bands. Moreover, further noise suppression could be achieved by incorporating Fabry--P\'erot etalons or volume Bragg gratings, potentially reducing the system DCR. Further improvements in efficiency can be pursued through the two central components of our system, namely the PPLN waveguide and the Si-SPAD, as well as through the optical path. For the PPLN waveguide, achieving near-vertical sidewalls is expected to increase the facet-coupling efficiency, while specialized treatments to repair wafer defects and optimize ICP etching \cite{shams-ansari_reduced_2022} could further reduce propagation losses. For the Si-SPAD, optimizing the AR coating and further reducing the dead layer thickness could bring the quantum efficiency closer to unity. Controlling defect densities in the silicon wafer and minimizing defects introduced during fabrication could enable operation at higher excess bias voltages while maintaining acceptable dark count rates and afterpulse probabilities, thereby increasing the avalanche probability further. Based on the estimated upper limits of the individual components, we project a maximum system PDE of 89.2\% for NIR UCSPDs, as detailed in Supplementary Note~1. The waveguide, Si-SPAD, and optical-path improvements discussed above provide possible routes toward this projected efficiency.



Moreover, future efforts could focus on the integration of the free-space optical system. By employing compact optomechanical assemblies and micro-optics, the beam-combining, waveguide-coupling, and spectral-filtering optics could be packaged more compactly, substantially reducing the footprint of the overall detector. Such integration holds promise for making the complete UCSPD module comparable in size to commercial InGaAs/InP single-photon detector modules.



\section*{Funding}
\noindent
Key R\&D Plan of Shandong Province (2024CXPT083);\par
\noindent
National Natural Science Foundation of China (T2125010);\par 
\noindent
Quantum Science and Technology--National Science and Technology Major Project (2021ZD0300800, 2021ZD0300802);\par 
\noindent
Shandong Provincial Natural Science Foundation (ZR202211110166).

\section*{Acknowledgments}
We thank Yi Yang for insightful discussions on the free-space optical system; Xin Li, Yang Gao, and Dai-Ying Wei for waveguide fabrication; Jing-Li Fan for building the \SI{1950}{\nano\meter} fiber amplifier; Bo Cao and Jiu-Peng Chen for helpful discussions on the manuscript. Q.Z. acknowledges the support from the New Cornerstone Science Foundation through the Xplorer Prize, the SAICT Experts Program, the Taishan Scholar Program of Shandong Province, and the Quancheng Industrial Experts Program. M.-Y.Z. acknowledges the support from the Taishan Scholar Program of Shandong Province and the Haiyou Plan Project of Jinan. 

\section*{Disclosures}
The authors declare no conflicts of interest.

\section*{Data availability}
The datasets generated in the current study are available from the corresponding author upon reasonable request.

\section*{Supplemental document}
See Supplement 1 for supporting content.

\bibliographystyle{opticajnl}
\bibliography{opg-bibliography}

\end{document}


\maketitle

\begingroup
\renewcommand\thefootnote{\dag}
\footnotetext{These authors contributed equally to this work.}
\endgroup



\section{Estimation of the maximum efficiency of each UCSPD component}
\label{note:supp-maximum-component-efficiencies}

\begin{table}[htpb]

\caption{Measured efficiencies and estimated maximum efficiencies of the UCSPD components.}
    \label{tab:supp-maximum-efficiency}
    \centering
    \small 
    \setlength{\tabcolsep}{2pt} 
    
\begin{tabularx}{\linewidth}{
        @{}
        >{\raggedright\arraybackslash}p{0.19\linewidth} 
        >{\centering\arraybackslash}p{0.12\linewidth}
        >{\centering\arraybackslash}p{0.14\linewidth}
        >{\raggedright\arraybackslash}X
        @{}
    }
\hline

    Component 
    & Measured efficiency
    & Estimated maximum efficiency 
    & Notes \\
\hline
    Signal and pump combiner
    & 95.6\%
    & 99.8\%
    & Nearly lossless dichroic mirror (99.9\%) and lens (99.9\%). \\
\hline
    Waveguide conversion efficiency
    & 90.1\%
    & 97.5\%
    & Maximum facet-coupling efficiency with nearly vertical sidewalls and symmetric upper and lower claddings (98.4\%), signal photons enter via a perfect AR coating (99.9\%), SFG photons exit via a perfect AR coating (99.9\%), optimized propagation losses of \SI{0.002}{\decibel\per\centi\meter} for the NIR signal and \SI{0.06}{\decibel\per\centi\meter} for the visible SFG field, and optimal pump power for maximum conversion efficiency. \\
\hline
    SFG photon routing and filtering
    & 93.3\%
    & 99.5\%
    & Nearly lossless SFG photon collection at the waveguide output (99.9\%), long-pass filter (99.9\%), short-pass filter (99.9\%), band-pass filter (99.9\%), and fiber connector (99.9\%). \\
\hline
    Si-SPAD PDE
    & 87.4\%\textsuperscript{1}
    & 92.1\%
    & Upper limit estimated from the simulated joint avalanche probability weighted by the Beer--Lambert absorption profile ($\alpha = 1.01\times10^{5}$~m$^{-1}$ at 780~nm) in a 28~$\mu$m-thick device, integrated over both optical passes with 68.43\% frontside reflectance and 0.5\% backside reflectance, assuming unity photon collection efficiency and neglecting dead-layer absorption. \\
\hline
    UCSPD PDE
    & 70.2\%
    & 89.2\%
    & Product of the estimated efficiencies of all optical components and the Si-SPAD PDE. \\
    \bottomrule
    
\end{tabularx}
    \par
    \raggedright

      \textsuperscript{1}The Si-SPAD PDE is inferred from the overall UCSPD PDE
      and the measured efficiencies of the other system components. It
      is slightly lower than the independently measured Si-SPAD PDE of
      88\% because a dead time of 175~ns was applied to suppress
      afterpulsing, thereby reducing the PDE under continuous-wave
      illumination.

\end{table}

Table~\ref{tab:supp-maximum-efficiency} summarizes the measured efficiencies and the estimated maximum efficiencies of the UCSPD components. In these estimates, nominally lossless optical components are assigned a transmission of $99.9\%$, representing an assumed practical engineering limit for AR-coated components. The remaining parameters are estimated from the best reported values in the literature and practical engineering limits based on our experience, assuming dedicated optimization of each parameter.

The waveguide conversion performance is estimated by numerically solving the coupled-mode equations for sum-frequency generation (SFG), accounting for the propagation losses of the interacting optical fields and the waveguide length. The complex field amplitudes are normalized to optical power such that
\begin{equation}
|a_j(x)|^2=P_j(x),
\label{eq:supp-power-normalization}
\end{equation}
where $a_j$ and $P_j$ denote the complex field amplitude and optical power, respectively, and $j=s,p,f$ labels the signal, pump, and SFG fields, respectively. The coupled-mode equations are
\begin{equation}
\left\{
\begin{aligned}
\frac{d a_s}{dx}
&=
-\frac{\alpha_s}{2}a_s
+i\kappa_s a_p^{*}a_f e^{i\Delta\beta x}, \\[6pt]
\frac{d a_p}{dx}
&=
-\frac{\alpha_p}{2}a_p
+i\kappa_p a_s^{*}a_f e^{i\Delta\beta x}, \\[6pt]
\frac{d a_f}{dx}
&=
-\frac{\alpha_f}{2}a_f
+i\kappa_f a_s a_p e^{-i\Delta\beta x},
\end{aligned}
\right.
\label{eq:supp-coupled-mode-equations}
\end{equation}
where $x$ is the propagation distance, $\alpha_j$ is the power attenuation coefficient of field $j$, $\kappa_j$ is the corresponding nonlinear coupling coefficient, and
\begin{equation}
\Delta\beta=\beta_f-\beta_s-\beta_p-\frac{2\pi}{\Lambda}
\label{eq:supp-phase-mismatch}
\end{equation}
is the phase mismatch, with $\beta_j$ denoting the propagation constant and $\Lambda$ the QPM period. For perfect quasi-phase matching, $\Delta\beta=0$.

For a specified waveguide length $L$, the coupled equations are numerically integrated from $x=0$ to $x=L$. The photon conversion efficiency within the waveguide is then calculated from the output SFG power as
\begin{equation}
\eta_{\mathrm{conv}}
=
\frac{P_f(L)\lambda_f}
     {P_s(0)\lambda_s},
\label{eq:supp-photon-conversion-efficiency}
\end{equation}
which represents the ratio of the SFG photon flux at the waveguide output to the signal photon flux coupled into the waveguide. The propagation losses are assumed to be \SI{0.002}{\decibel\per\centi\meter} for the NIR signal \cite{shams-ansari_reduced_2022} and \SI{0.06}{\decibel\per\centi\meter} for the visible SFG field \cite{desiatov_ultra-low-loss_2019}. A waveguide length of \SI{1}{\centi\meter} is assumed. At the optimal pump power, $\eta_{\mathrm{conv}}$ is estimated to reach $99.3\%$. Further shortening of the waveguide is expected to bring this value closer to unity, but would require a significantly higher pump intensity within the waveguide, potentially causing damage and compromising system stability.

\begin{figure}[htbp]
  \centering
  \includegraphics[width=0.85\linewidth]{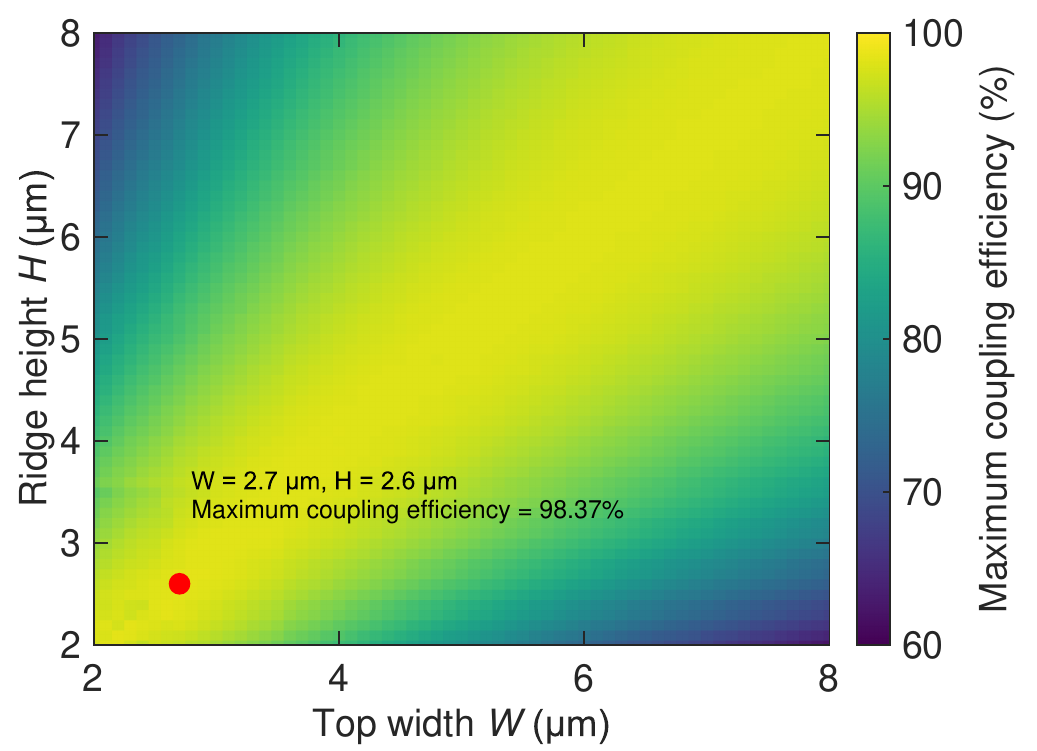}
  \caption{\textbf{Gaussian-mode coupling with nearly vertical sidewalls.} Simulated coupling efficiency for a waveguide with a sidewall angle of \SI{88}{\degree} and symmetric upper and lower claddings.}
  \label{fig:supp-best-coupling}
\end{figure}

Fig.~\ref{fig:supp-best-coupling} shows the simulated maximum coupling efficiency. The coupling efficiency is estimated using the normalized overlap between a Gaussian field and the waveguide mode, as defined in Eq.~(2) in the main text. Since the Gaussian field is circularly symmetric, a waveguide mode with a more symmetric transverse profile is expected to exhibit a higher overlap with the Gaussian field. Therefore, a waveguide with nearly vertical sidewalls, similar values of $W$ and $H$, and symmetric upper and lower claddings is desirable. A sidewall angle of approximately \SI{88}{\degree} is adopted as a practically achievable value \cite{takigawa_lithium_2014}, yielding a maximum simulated coupling efficiency of $98.4\%$.

\begin{figure}[htbp]
  \centering
  \includegraphics[width=0.7\linewidth]{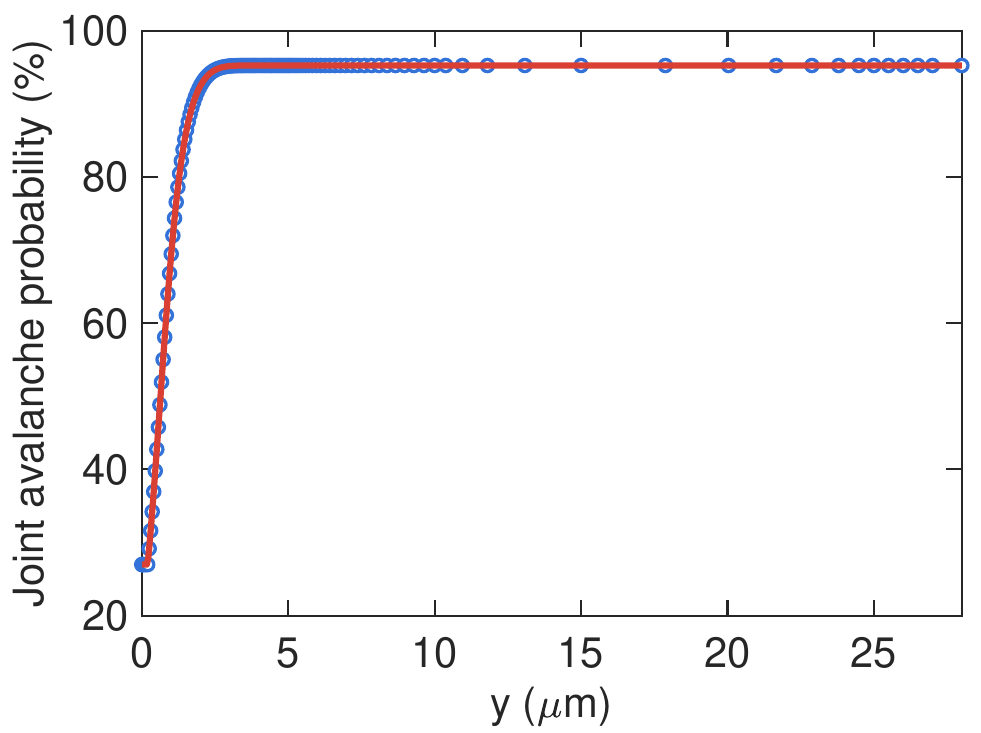}
\caption{\textbf{Simulated joint avalanche probability of the Si-SPAD.} Joint avalanche probability 
$P_{\mathrm{joint}}(y)$ as a function of the depth~$y$ in the \SI{28}{\micro\meter}-thick 
backside-illuminated Si-SPAD, obtained from numerical device simulations at an excess bias 
voltage of \SI{50}{\volt}. $P_{\mathrm{joint}}(y)$ combines the position-dependent electron- 
and hole-initiated avalanche probabilities. The depth~$y$ is measured from the front side of the device, and signal photons are incident from the backside 
($y = \SI{28}{\micro\meter}$). Blue 
circles: simulated data; red solid line: interpolation.}
  \label{fig:supp-spad-avalanche-probability}
\end{figure}

To estimate the upper-limit photon detection efficiency (PDE) of the Si-SPAD,
the position-dependent electron- and hole-initiated avalanche probabilities
were obtained from numerical device simulations and combined to determine the
joint avalanche probability, $P_{\mathrm{joint}}(y)$ (see Fig.~\ref{fig:supp-spad-avalanche-probability}). The probability that an
incident photon is absorbed at a given depth and subsequently triggers an
avalanche was evaluated directly by weighting $P_{\mathrm{joint}}(y)$ with the
local photogenerated carrier distribution. For a $28\,\mu\mathrm{m}$-thick
backside-illuminated device, this distribution was calculated using the
Beer--Lambert law with a silicon absorption coefficient of
$1.01\times10^{5}\,\mathrm{m}^{-1}$ at $780\,\mathrm{nm}$. Both the initial
backside-to-frontside pass and the return pass following reflection at the
frontside $\mathrm{Si}/\mathrm{SiO}_{2}/\mathrm{Al}$ stack were included. For a
$500\,\mathrm{nm}$-thick $\mathrm{SiO}_{2}$ layer, coherent thin-film analysis
yields an effective frontside reflectance of $68.43\%$. The residual reflectance of
the backside incidence interface was assumed to be $0.5\%$. By directly integrating the depth-dependent
probability of absorption followed by avalanche triggering over both optical
passes, the estimated upper-limit PDE is $92.1\%$, assuming unity photon
collection efficiency and neglecting additional losses associated with
effective dead-layer absorption and other device non-idealities.

\section{Waveguide parameter simulation}
\label{note:supp-waveguide-parameter-simulation}

\begin{figure}[htpb]
  \centering
  \includegraphics[width=0.7\linewidth]{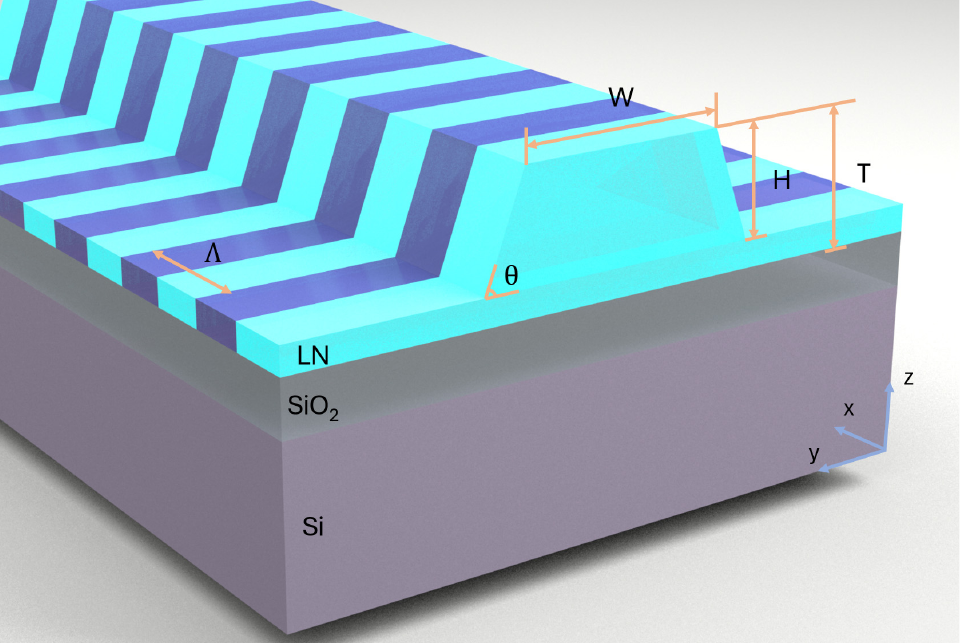}
  \caption{Schematic of the waveguide geometry.}
  \label{fig:supp-waveguide-geometry}
\end{figure}

A schematic of the waveguide geometry is shown in Fig.~\ref{fig:supp-waveguide-geometry}. The top width $W$ and ridge height $H$ are controlled through ultraviolet photolithography and ICP etching, respectively, while the sidewall angle $\theta$ is fixed at approximately \SI{63}{\degree} by the current etching recipe. The LN film thickness $T$ is \SI{7.5}{\micro\meter}, as supplied.

\begin{figure}[htpb]
  \centering
  \includegraphics[width=1\linewidth]{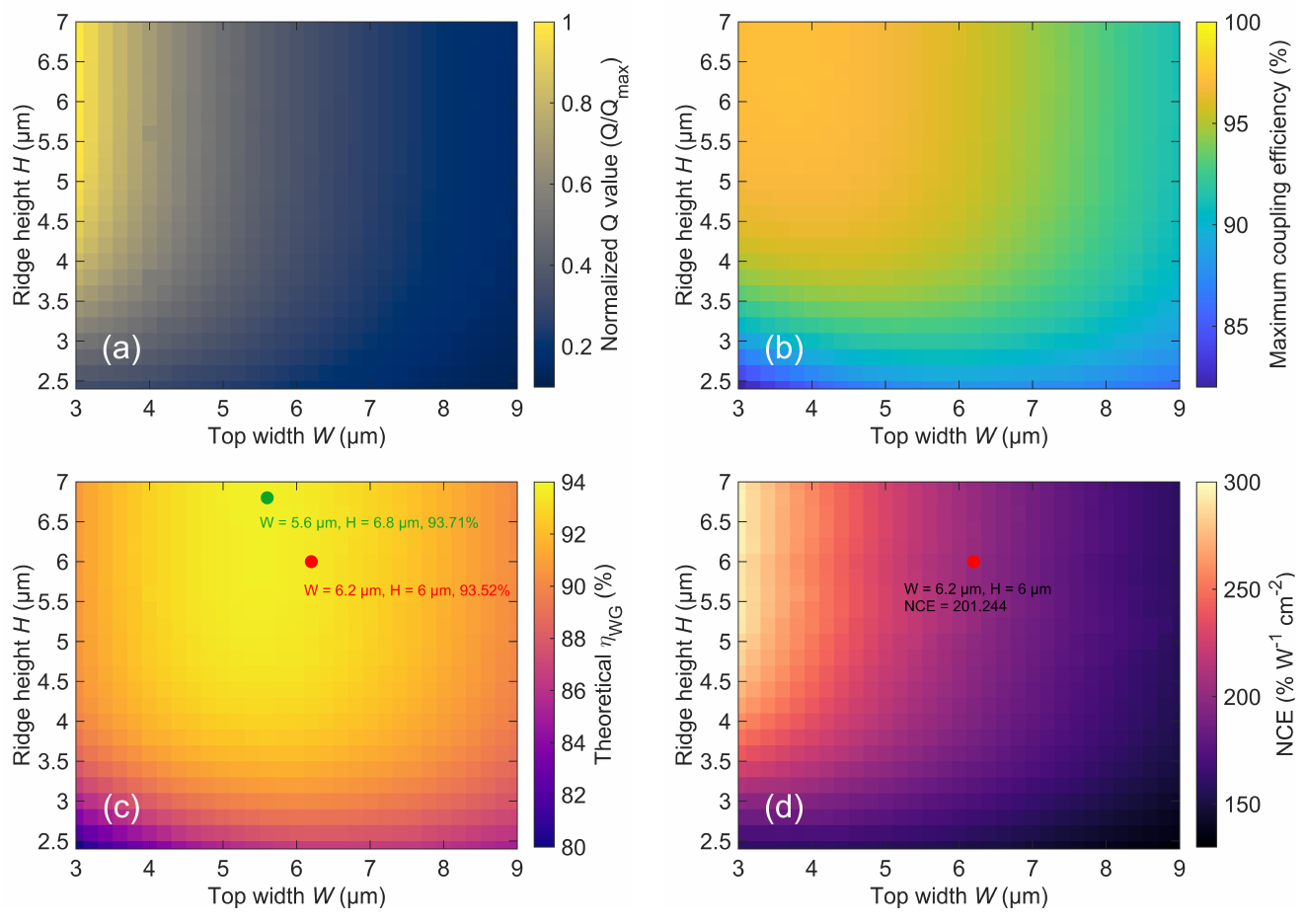}
  \caption{\textbf{Waveguide geometry optimization.} (a) Simulated $Q$ at \SI{780}{\nano\meter}, normalized to its maximum value over the simulated geometries. The $Q$ distribution at \SI{1300}{\nano\meter} is similar to that at \SI{780}{\nano\meter}; (b) Simulated coupling efficiency $\eta_{\mathrm{coupling}}$ into the $\mathrm{TM}_{00}$ waveguide mode; (c) Simulated waveguide conversion efficiency $\eta_{\mathrm{WG}}$; (d) Simulated normalized conversion efficiency $\eta_{\mathrm{norm}}$.}
  \label{fig:supp-waveguide-geometry-simulation}
\end{figure}

We perform a parameter sweep combining numerical simulations with experimental characterization. The maximum coupling efficiency $\eta_{\mathrm{coupling}}$ is calculated from the normalized Gaussian overlap described in Eq.~(2) in the main text. Since the simulated $Q$ is proportional to the propagation loss, the measured propagation loss of a reference waveguide with specified $W$ and $H$ is used to calibrate the relationship between $Q$ and propagation loss at each wavelength. This allows us to estimate the propagation losses of other geometries at both the signal and SFG wavelengths, assuming comparable sidewall roughness across geometries. The estimated losses are then converted to linear power attenuation coefficients and substituted into the coupled-mode equations described in Note~\ref{note:supp-maximum-component-efficiencies} to calculate the maximum photon conversion efficiency within the waveguide, $\eta_{\mathrm{conv}}$. The product $\eta_{\mathrm{coupling}}\eta_{\mathrm{conv}}$ gives the estimated waveguide conversion efficiency $\eta_{\mathrm{WG}}$, and the geometry is optimized to maximize this value. As shown in Fig.~\ref{fig:supp-waveguide-geometry-simulation}(c), the optimal geometry is $W=\SI{5.6}{\micro\meter}$ and $H=\SI{6.8}{\micro\meter}$, which we adopt as our design. However, lithographic and hard-mask pattern-transfer biases result in a fabricated top width of $W=\SI{6.2}{\micro\meter}$. In addition, the etched waveguide deviates from the ideal trapezoidal cross section: extended footings with much shallower sidewall angles form at the bottom corners because of sidewall micromasking caused by LN redeposition. This reduces the effective ridge height to $H=\SI{6}{\micro\meter}$. These geometric deviations slightly reduce the predicted $\eta_{\mathrm{WG}}$ from $93.7\%$ to $93.5\%$.

\section{Waveguide propagation loss characterization}
\label{note:supp-propagation-loss-characterization}

We characterized the propagation loss of auxiliary waveguides using
Fabry--Pérot (FP) fringe contrast \cite{regener_loss_1985}. Reflections
from the nominally normal end facets form a low-finesse cavity. At fixed
facet reflectivities, higher propagation loss attenuates the light that
makes additional round trips and reduces the fringe visibility.

We recorded the transmitted optical power $I$ with a photodiode while
sweeping the laser wavelength around \SI{1300}{\nano\meter} to record the FP fringes. For each fringe minimum $j$, we
divided the power at the minimum by the mean power at the two
bracketing peaks. We averaged these local valley-to-peak ratios over
the $N$ fringe minima included in the analysis:
\begin{equation}
r_j =
\frac{I_{\min,j}}
{\bigl(I_{\max,j}^{\mathrm{left}} + I_{\max,j}^{\mathrm{right}}\bigr)/2},
\qquad
\bar{r} = \frac{1}{N}\sum_{j=1}^{N} r_j.
\end{equation}
The mean ratio $\bar{r}$ gives the fringe visibility
\begin{equation}
V = \frac{1-\bar{r}}{1+\bar{r}}.
\end{equation}
For a waveguide of length $L$ in centimeters with end-facet power
reflectivities $R_1$ and $R_2$, the propagation loss is
\begin{equation}
\alpha_{\mathrm{dB/cm}}
=
\frac{4.343}{L}
\ln\left[
\sqrt{R_1R_2}\,
\frac{1+\sqrt{1-V^2}}{V}
\right].
\end{equation}

\begin{figure}[htbp]
    \centering

    \begin{subfigure}[b]{0.32\textwidth}
        \centering
        \includegraphics[width=\linewidth]{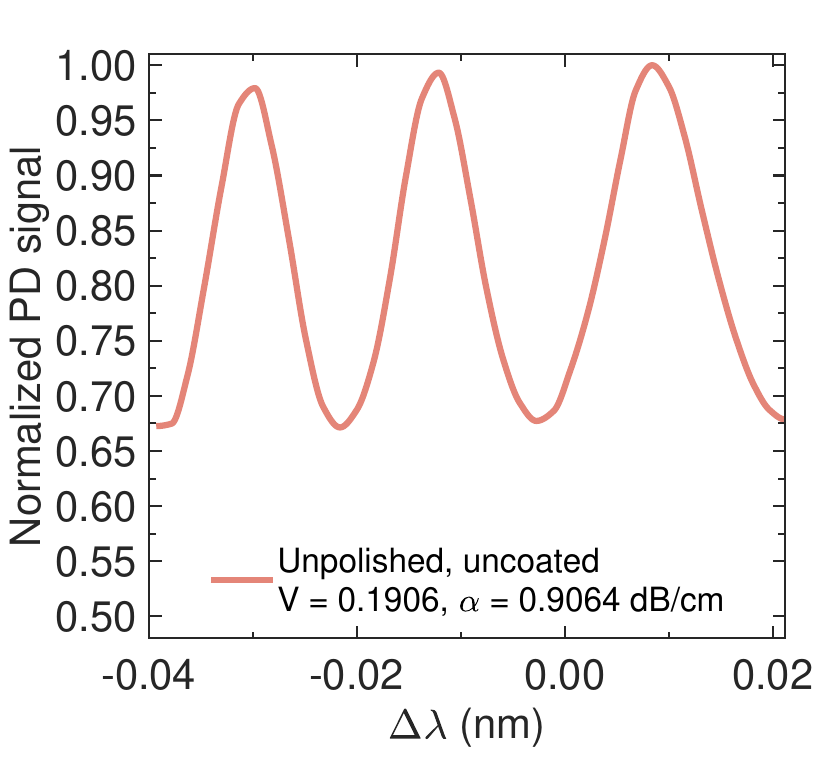}
        \caption{}
        \label{fig:supp-fp-panel-a}
    \end{subfigure}
    \hfill
    \begin{subfigure}[b]{0.32\textwidth}
        \centering
        \includegraphics[width=\linewidth]{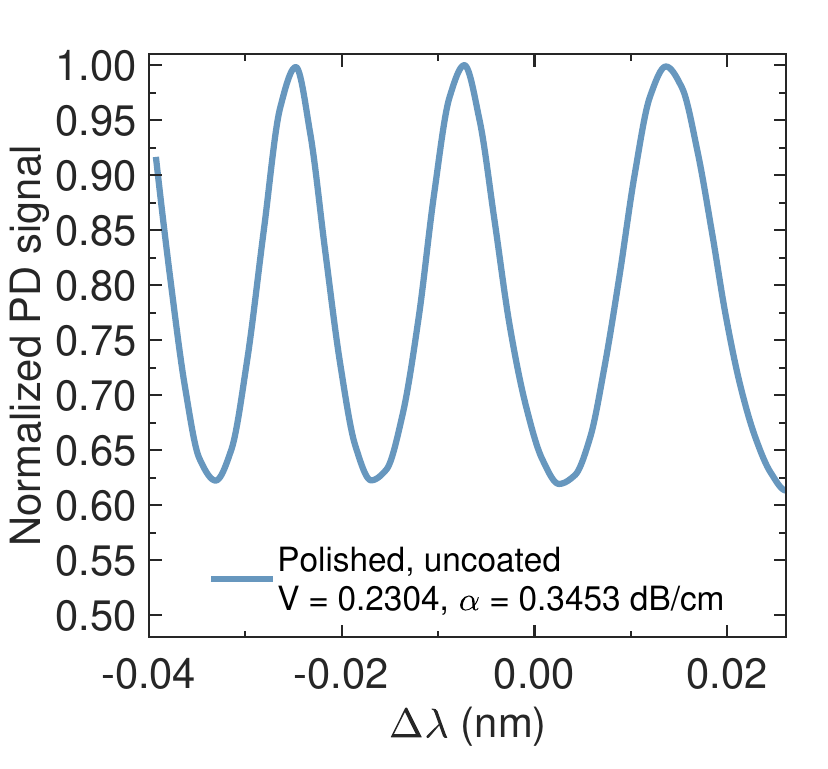}
        \caption{}
        \label{fig:supp-fp-panel-b}
    \end{subfigure}
    \hfill
    \begin{subfigure}[b]{0.32\textwidth}
        \centering
        \includegraphics[width=\linewidth]{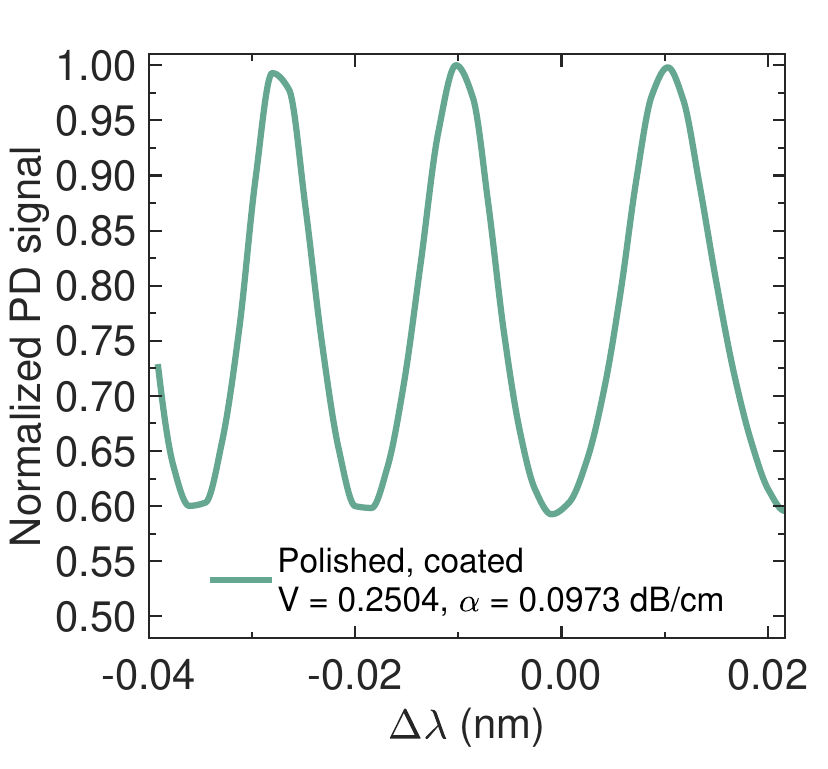}
        \caption{}
        \label{fig:supp-fp-panel-c}
    \end{subfigure}

    \caption{(a) FP measurements at \SI{1300}{\nano\meter} without sidewall treatment. (b) FP measurements at \SI{1300}{\nano\meter} with sidewall polishing alone. (c) FP measurements at \SI{1300}{\nano\meter} with both sidewall polishing and tantala coating.}
    \label{fig:supp-propagation-loss-characterization-FP}
\end{figure}

Fig.~\ref{fig:supp-propagation-loss-characterization-FP} compares the
FP fringes of the unpolished, polished, and polished tantala-coated
waveguides. The plotted traces were processed separately for
visualization by smoothing and normalizing each trace to its own
maximum. For the loss calculation, we used the same nominal
power reflectivity for both end facets of all three samples.
The normal-incidence Fresnel estimate for an uncoated waveguide--air
interface gives
$R_1 = R_2 = [(n_{\mathrm{eff}}-1)/(n_{\mathrm{eff}}+1)]^2
\approx \SI{13.16}{\percent}$ at \SI{1300}{\nano\meter},
with $n_{\mathrm{eff}} = 2.1383$. The polished, tantala-coated waveguide
exhibited the highest fringe visibility and, under this common
facet-reflectivity assumption, yielded the lowest apparent propagation
loss of \SI{0.097}{\decibel\per\centi\meter}.

\section{Normalized conversion efficiency}
\label{note:supp-normalised-conversion-efficiency}

The normalized conversion efficiency ($\eta_{\mathrm{norm}}$) is defined as
\begin{equation}
\eta_{\mathrm{norm}} =
\frac{32d_{33}^2}{\varepsilon_0 c n_{\mathrm{s}}n_{\mathrm{p}}n_{\mathrm{SFG}}\lambda_{\mathrm{s}}\lambda_{\mathrm{SFG}}S_{\mathrm{eff}}},
\label{eq:supp-normalised-conversion-efficiency}
\end{equation}
where $n_i$ ($i=\mathrm{s},\mathrm{p},\mathrm{SFG}$) denotes the effective refractive index of the corresponding signal, pump, or SFG mode, $\lambda_i$ denotes the corresponding wavelength, and $S_{\mathrm{eff}}$ is the effective interaction area of the three fields. The effective interaction area is defined as
\begin{equation}
S_{\mathrm{eff}} =
\frac{
\left[\iint \lvert E_{\mathrm{p}}(y,z)\rvert^2\,\mathrm{d}y\,\mathrm{d}z\right]
\left[\iint \lvert E_{\mathrm{s}}(y,z)\rvert^2\,\mathrm{d}y\,\mathrm{d}z\right]
\left[\iint \lvert E_{\mathrm{SFG}}(y,z)\rvert^2\,\mathrm{d}y\,\mathrm{d}z\right]
}{
\left|\iint_{\mathrm{LN}} E_{\mathrm{p}}(y,z)\,E_{\mathrm{s}}(y,z)\,E_{\mathrm{SFG}}^*(y,z)\,\mathrm{d}y\,\mathrm{d}z\right|^2
},
\label{eq:supp-effective-interaction-area}
\end{equation}
where $E_i$ denotes the $z$-component of the electric field for mode $i$. The integrals in the numerator extend over the entire simulation cross section, whereas the overlap integral in the denominator is evaluated only over the LN core. The laboratory $z$-axis is aligned with the crystal $z$-axis \cite{chang2016thin}. The simulated $\eta_{\mathrm{norm}}$, expressed in \si{\percent\per\watt\per\centi\meter\squared}, quantifies the strength of the SFG interaction within the waveguide. In general, a smaller $W$ and a larger $H$ lead to a smaller $S_{\mathrm{eff}}$ through stronger field confinement and overlap within the nonlinear medium. For $W=\SI{6.2}{\micro\meter}$ and $H=\SI{6}{\micro\meter}$, the simulated normalized conversion efficiency is \SI{201.2}{\percent\per\watt\per\centi\meter\squared} (see Fig.~\ref{fig:supp-waveguide-geometry-simulation}(d)).

\section{Si-SPAD surface reflectance characterization}
\label{note:supp-spad-surface-reflectance}

\begin{figure}[htpb]
  \centering
  \includegraphics[width=0.7\linewidth]{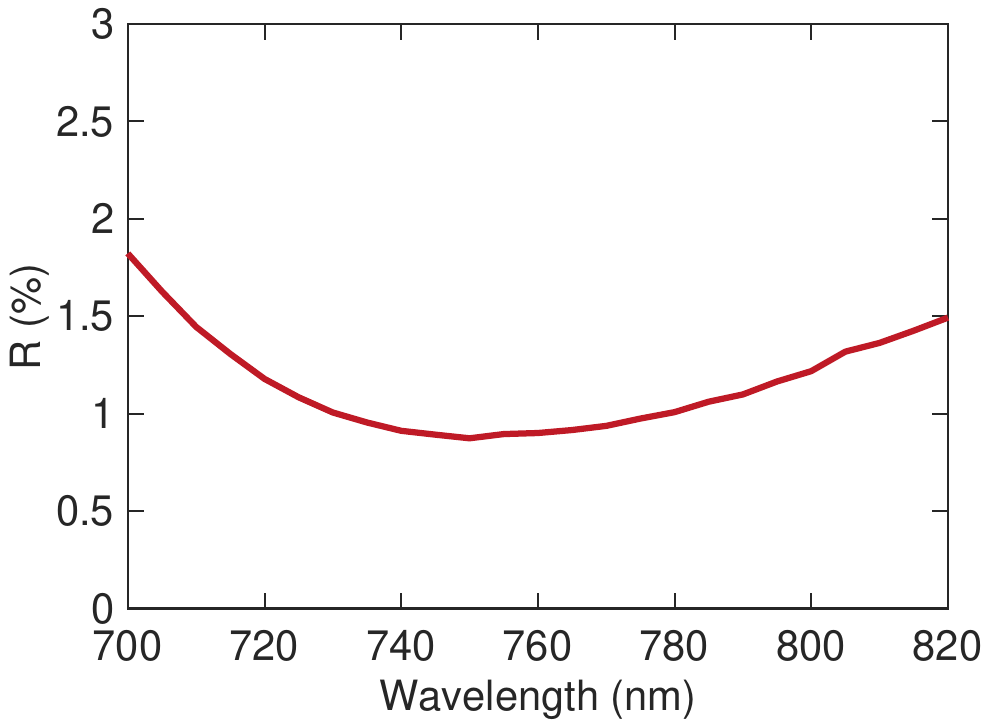}
  \caption{\textbf{Si-SPAD surface reflectance.} The measured reflectance spectrum of the anti-reflection (AR) coating on a witness sample coated together with the light-incidence surface of the Si-SPAD chip in the wavelength region around 780~nm.}
  \label{fig:supp-spad-surface-reflectance}
\end{figure}

The measured reflectance spectrum is shown in Fig.~\ref{fig:supp-spad-surface-reflectance}.

\begin{table}[htpb]
\caption{Measured optical transmission of the components and component groups used in the UCSPD system at the relevant wavelengths.}
    \label{tab:supp-component-transmission}
    \centering
    \small
    \renewcommand{\arraystretch}{1.3}

    \begin{tabular}{cc}
    \toprule
    Component or component group & Optical transmission \\
    \midrule
    AL1 and two HR mirrors at \SI{1300}{\nano\meter} & 96.5\% \\
    DM1 at \SI{1300}{\nano\meter} & 99.4\% \\
    AL3 at \SI{1300}{\nano\meter} & 99.7\% \\
    AL4 at \SI{780}{\nano\meter} & 99.4\% \\
    DM2 at \SI{780}{\nano\meter} & 98.9\% \\
    SP at \SI{780}{\nano\meter} & 99.5\% \\
    LP at \SI{780}{\nano\meter} & 99.3\% \\
    BP at \SI{780}{\nano\meter} & 99.0\% \\
    AL5 and fiber connector at \SI{780}{\nano\meter} & 97.0\% \\
    \bottomrule
    \end{tabular}

\end{table}




\section{Optical component transmission}
\label{note:supp-optical-component-transmission}

The measured optical component transmissions are listed in Table~\ref{tab:supp-component-transmission}. The transmission of each component is measured using a collimated laser beam at the relevant wavelength. To measure lens transmission, two identical lenses are placed in series and aligned so that the beam sizes before and after the lens pair are the same. The transmission of each lens is then inferred by taking the square root of the measured transmission through the pair.





\bibliographystyle{opticajnl}
\bibliography{supp-bibliography}